\documentclass[acmsmall,screen,nonacm]{acmart}
\usepackage{array}

\usepackage{algorithm}
\usepackage{algorithmic}
\usepackage{tikz}

\setcopyright{none}
\renewcommand\footnotetextcopyrightpermission[1]{}

\newcommand{\lin}{L_{\mathrm{in}}}
\newcommand{\lout}{L_{\mathrm{out}}}
\newcommand{\pathAA}{\mathrm{AA}}
\newcommand{\pathBB}{\mathrm{BB}}
\newcommand{\pathAB}{\mathrm{AB}}
\newcommand{\pathBA}{\mathrm{BA}}
\newcommand{\argmin}{\mathop{\mathrm{arg\,min}}}

\begin{document}

\title{Characterizing and Exploiting Dispatch Regimes in Heterogeneous On-Device LLM Inference}

\author{Seongjin Yun}
\orcid{0000-0003-4082-2052}

\email{yun38@etri.re.kr}
\affiliation{\institution{Electronics and Telecommunications Research Institute (ETRI)}
  \city{Daejeon}
  \country{Republic of Korea}}

\author{Gunju Park}
\orcid{0000-0002-6734-8648}

\email{parkgj@etri.re.kr}
\affiliation{\institution{Electronics and Telecommunications Research Institute (ETRI)}
  \city{Daejeon}
  \country{Republic of Korea}}

\author{Seungtae Hong}
\authornote{Corresponding author}
\orcid{0000-0003-0273-3542}

\email{sthong@etri.re.kr}
\affiliation{\institution{Electronics and Telecommunications Research Institute (ETRI)}
  \city{Daejeon}
  \country{Republic of Korea}}
\affiliation{\institution{University of Science and Technology (UST)}
  \city{Daejeon}
  \country{Republic of Korea}}

\author{Youjin Kim}
\orcid{0000-0003-1803-3874}

\email{youjin@etri.re.kr}
\affiliation{\institution{Electronics and Telecommunications Research Institute (ETRI)}
  \city{Daejeon}
  \country{Republic of Korea}}

\author{Jeong-Si Kim}

\email{sikim00@etri.re.kr}
\affiliation{\institution{Electronics and Telecommunications Research Institute (ETRI)}
  \city{Daejeon}
  \country{Republic of Korea}}

\renewcommand{\shortauthors}{Yun et al.}

\begin{abstract}
As embedded systems such as robots and field equipment run language models on heterogeneous on-device platforms, it is difficult to decide which processors execute each request.
The optimal execution path changes with request length, energy-delay preference, and operating conditions.
However, the existing dispatchers select processors from input length alone or predict output length by a fixed rule.
This causes the platform to use unsuitable processors or spend latency and energy on predictions that do not change the path.
To address this problem, we characterize which information decides the execution path, and propose a regime-aware dispatcher that reads the path from an offline map and predicts output length only where it could be worth the cost.
The relative delay and energy of two processors determine where output length matters.
On a Jetson AGX Orin and an x86 host with a Mobilint NPU, the preference alone decides the path in 67\% of the evaluated cases.
Profiles at four length combinations already exclude all of these cases and retain every case in which the full profiles show no fixed path within 1\% of the per-request optimum.
On these platforms, the dispatcher keeps total cost under every evaluated preference within about 3.6\% of the per-request optimum, versus 8.7\% for the best fixed path, in trace-based evaluation with active energy, controlled output lengths, and input-length KV-cache transfer.
The gain is larger for the initial delay than for the completion delay, where predictions are inexpensive but rarely improve path selection.
\end{abstract}

\begin{CCSXML}
<ccs2012>
 <concept>
  <concept_id>10010520.10010553.10010562</concept_id>
  <concept_desc>Computer systems organization~Embedded systems</concept_desc>
  <concept_significance>500</concept_significance>
 </concept>
 <concept>
  <concept_id>10010520.10010521.10010542.10010546</concept_id>
  <concept_desc>Computer systems organization~Heterogeneous (hybrid) systems</concept_desc>
  <concept_significance>500</concept_significance>
 </concept>
 <concept>
  <concept_id>10010583.10010662.10010674</concept_id>
  <concept_desc>Hardware~Power estimation and optimization</concept_desc>
  <concept_significance>300</concept_significance>
 </concept>
 <concept>
  <concept_id>10010147.10010178.10010179</concept_id>
  <concept_desc>Computing methodologies~Natural language processing</concept_desc>
  <concept_significance>100</concept_significance>
 </concept>
</ccs2012>
\end{CCSXML}

\ccsdesc[500]{Computer systems organization~Heterogeneous (hybrid) systems}
\ccsdesc[500]{Computer systems organization~Embedded systems}
\ccsdesc[300]{Hardware~Power estimation and optimization}
\ccsdesc[100]{Computing methodologies~Natural language processing}

\keywords{On-device inference, large language models, energy-delay trade-off, heterogeneous computing, runtime dispatch, phase disaggregation}

\maketitle

\raggedbottom
\clubpenalty=10000
\widowpenalty=10000
\displaywidowpenalty=10000

\section{Introduction}
\label{sec:introduction}

Embedded cyber-physical systems such as robots and field equipment run small language models (SLMs) on the device when user data should stay local or a server round trip is unavailable. The platform serves one user and runs the requests one at a time, from a quick question during a task to step-by-step guidance from a long manual. Each request consumes energy, which is limited by a battery or by power and thermal budgets, while the user waits for the answer. The platform and the application weigh this energy against the delay, and this preference changes during operation. For example, a battery-powered platform may favor energy on battery and delay on wall power \cite{ellie2025}, and an application may stream an answer to an operator facing an equipment warning and later need only a completed summary for the work log. On-device platforms increasingly provide CPUs, GPUs, and NPUs \cite{heteroinfer2025}, and an NPU may also be attached to an embedded module or an industrial PC. It is therefore difficult to decide which processors execute each request under the current preference.

The difficulty comes from the two phases of an autoregressive SLM, which stress different resources. Prefill processes the input tokens in parallel and is bound by compute, whereas decoding reads the growing key-value (KV) cache for every generated token and is bound by memory bandwidth \cite{kvcache2}. A processor that suits one phase with its inference backend could cost more in the other \cite{npuready2026}, and the cheaper processor also differs by whether latency or energy is counted. An execution path may therefore split the phases between processors. When one processor is cheaper for prefill and another for decoding, the optimal path could switch at a crossover output length, and the output length, unlike the input length, is known only as generation proceeds. If the crossover lies inside the output range, one path per energy or performance mode is not sufficient, because short and long answers favor different paths under the same preference. If the preference or the input length moves the crossover out of this range, the output length no longer changes the path, and a prediction of it adds only its cost. The clock of a processor, a pause before the request, or a concurrent workload can move the crossover as well. A dispatcher therefore needs different information when the preference or such an operating condition changes.

The existing heterogeneous runtimes \cite{heteroinfer2025} and phase-disaggregated systems \cite{kvcache2} improve efficiency for a fixed objective or latency target. Profile-based runtimes select execution settings from information given at arrival, such as input length \cite{core2026}, and length-aware methods add output-length information to placement \cite{ellie2025} and scheduling decisions \cite{SSJF}. However, each of them fixes in advance the information it uses. None checks before any prediction whether the current request needs it. This causes a fixed path or an input-length table to incur a loss where the crossover lies inside the output range. The length-aware methods predict output length for every request, and the length-based dispatcher \cite{lengthdispatch2026} predicts on which side of one threshold it lies and places the whole request on one of two processors. Since this prediction runs before prefill on an on-device platform, it adds to the delay the user sees and draws on the same energy budget. The length-based dispatcher also showed that a prediction helps only within a middle range of preferences. What sets this range on another platform remains open. Therefore, it is necessary to determine which information decides the path under the current preference and whether a prediction is worth its cost.

In this paper, we determine which information decides the execution path before any prediction runs. The key observation is that the request lengths matter mainly near the preference at which two processors cost the same. Away from this point, one path is cheaper for nearly every request. The crossovers between execution paths therefore divide the preferences and request lengths into information regimes, where the preference alone, input length, or output length decides the path. These regimes follow from the delay and energy of each path. The hardware therefore determines in advance what the dispatcher has to know about a request, and the regimes can be derived offline from the execution profiles of each operating condition. Based on this characterization, we propose a regime-aware dispatcher that stores these regimes in one map per condition. For each request, the dispatcher looks up the path by the preference and then by the input length. It invokes a length predictor only where the path still depends on the output length and the prediction could be worth its cost. Most requests are thus dispatched without spending latency or energy on a prediction.

This paper makes three contributions. First, we characterize what decides the execution path of an SLM request and show that the preference alone decides it in 67\% of the evaluated combinations of preference, target pair, and model. The weight at which two paths tie explains where per-request dispatch is needed and how this need changes as a processor slows down. Second, we quantify what an output-length prediction may cost on a platform that serves one user, which gives length predictors a latency budget of tens of milliseconds. Third, we derive the regime-aware dispatcher from these two results and evaluate it on four target pairs and four models, where it keeps total cost under every evaluated preference within about 3.6\% of the per-request optimum, versus 8.7\% for the best fixed path. Executing the policies on the board confirms that predicting for every request and never predicting each cost more than the dispatcher under one of the tested preferences.

In the rest of this paper, Section~\ref{sec:formulation} describes the system model and the platforms, Section~\ref{sec:related} reviews related work, Section~\ref{sec:char} characterizes the regimes, Section~\ref{sec:scheme} derives the dispatcher, and Section~\ref{sec:experiments} evaluates it.

\section{System Model}
\label{sec:formulation}

\subsection{Serving System}
\label{sec:serving}

For a fixed SLM and generation configuration, an execution target is a processor paired with an inference backend. We consider a primary target $A$ and a secondary target $B$ as a given pair of candidates on an on-device platform, which may provide additional targets. The serving runtime queues overlapping requests and executes them one at a time, as single-slot inference servers do.

An execution path assigns a target to each of the two phases, which may share a target or use different targets when the runtime supports the required KV-cache transfer. The feasible path set of a target pair is $U\subseteq\{\pathAA,\pathBB,\pathAB,\pathBA\}$, where each label names the prefill and the decode target. A path that uses both targets is a split path.

The user or the operating system supplies an energy-delay preference \cite{ellie2025}. Serving systems set separate latency targets for the first token and for each later token \cite{DynamoLLM}, and we express them as the relative importance of an initial response and a completed answer. We count this importance as part of the preference, which we denote by $s$. The preference is known at arrival and may vary on the same platform.

Request $r$ arrives with known input length $\lin$ and unknown output length $\lout$ within a supported range. Before it executes, the dispatcher maps the request and the preference to a feasible path $\pi(r,s)\in U$. This policy may use cost profiles for its fixed platform and model. The dispatcher can decide from the preference alone, after reading the input length, or after obtaining an estimate $\hat L_{\mathrm{out}}$ of the output length, and this estimate is produced before prefill. The problem is to determine which of these suffices for each preference and input length on a given platform and model. We assume a length predictor that is trained on requests of the deployment, as S3 fine-tunes its predictor for each dataset \cite{S3}, and the dispatcher decides when to run it.

\subsection{Execution Costs}
\label{sec:costs}

We compare paths for a request under a fixed operating condition. This condition covers everything outside the request that changes the delay or energy of a path, such as the clock and power setting of each processor \cite{synergai2026}, a pause before the request, or a concurrent workload. The preference only weighs this delay and energy. The delay terms cover execution time and exclude queueing, which is rare for one user who waits for each answer. For a path and request, $D_p$ denotes the initial delay, after which the answer is generated without interruption, and $D_d$ denotes the delay of subsequent decoding. The initial delay includes prefill, per-request setup, and any KV-cache transfer. The prefill target can emit the first token before the cache moves, but the answer does not continue until the decode target holds the cache. If the transfer were excluded, a split path could lower $D_p$ by emitting one token early. Where no transfer is needed, $D_p$ equals the time to first token. The completion delay is then $D_p+D_d$, and $E$ denotes the total energy of both phases and of any transfer.

Prefill delay grows with input length through a linear and a quadratic term, whereas decoding delay grows with output length at a per-token delay that rises with the accessed context \cite{ellie2025}. All paths are compared at the same output length.

\subsection{Dispatch Objective}
\label{sec:objective}

We compare paths by a weighted energy-delay product. The energy-delay product comes from microprocessor energy analysis \cite{edp} and is used for on-device selection \cite{ellie2025}. A scheduler for heterogeneous accelerators weights execution time and energy by a preference given at runtime, with two weights that sum to one \cite{thermos2025}. We use such weights as exponents of the product rather than as factors of a sum, because a product compares relative energy and delay changes without a conversion between joules and seconds. We additionally weight the initial response and the subsequent generation separately. The preference is $s=(w,\gamma)$, where the energy-delay weight $w\in[0,1]$ trades energy against delay and $\gamma\geq0$ weights the decoding delay, which gives the weighted delay $D_\gamma=D_p+\gamma D_d$. $\gamma=0$ counts only the initial delay, as for an answer that the user reads while it is streamed, and $\gamma=1$ counts the completion delay, as for a summary that is needed as a whole. $E$ covers both phases for every $\gamma$. Equation~\eqref{eq:wedp} defines the cost of a path $u$ for one request from its energy $E$ and its weighted delay $D_\gamma$ at the lengths of the request.
\begin{equation}
 J_s(u)=E^{1-w}D_\gamma^{\,w}.
 \label{eq:wedp}
\end{equation}
The product expresses preferences, not hard delay or energy constraints. An output-length prediction runs before execution and adds its energy $e$ and latency $t$ to the request, which then costs $F_s(u)=(E+e)^{1-w}(D_\gamma+t)^w$.

Once the realized output length is known, the path with the lowest $J_s$ is the per-request optimum, which is not a deployable rule because $\lout$ is unknown at arrival. Equation~\eqref{eq:normalized_gap} gives the optimality gap of a policy $\pi$ with cost $c_\pi(r)$ to this optimum over the requests served under one preference.
\begin{equation}
  \mathrm{gap}(\pi)=
 \frac{\sum_{r}c_\pi(r)}
      {\sum_{r}\min_uJ_s(u)}-1.
 \label{eq:normalized_gap}
\end{equation}
The cost of the selected path includes the prediction cost, which the per-request optimum excludes. Table~\ref{tab:notation} summarizes the notation.

\begin{table}[t]
\caption{Notation.}
\label{tab:notation}
\centering
\scriptsize
\setlength{\tabcolsep}{2pt}
\begin{tabular*}{\linewidth}{@{\extracolsep{\fill}}llcllc@{}}
\toprule
Symbol & Description & Sec. & Symbol & Description & Sec. \\
\midrule
$\lin$, $\lout$ & Input and output length of a request & \ref{sec:serving} & $U$ & Feasible paths of a target pair & \ref{sec:serving} \\
$\hat L_{\mathrm{out}}$ & Predicted output length & \ref{sec:serving} & $c_\pi$ & Cost of a request under a policy & \ref{sec:objective} \\
$s=(w,\gamma)$ & Preference & \ref{sec:serving} & $\tau$ & Crossover output length of two paths & \ref{sec:regimes} \\
$w$ & Energy-delay weight, larger for delay & \ref{sec:objective} & $w_{\mathrm{tie}}$ & Tie weight, at which two paths cost the same & \ref{sec:regimes} \\
$\gamma$ & Weight of the decoding delay & \ref{sec:objective} & $u_0$ & Path kept without a prediction & \ref{sec:budget} \\
$D_p$, $D_d$ & Initial delay and decoding delay & \ref{sec:costs} & $\chi$ & Flag that a prediction could be worth its cost & \ref{sec:map} \\
$D_\gamma$ & Weighted delay, $D_p+\gamma D_d$ & \ref{sec:objective} & $\pi_0^\star$ & Best fixed path per preference, chosen in hindsight & \ref{sec:setup} \\
$E$ & Energy of both phases and any transfer & \ref{sec:costs} & $\pi_1$ & Policy that uses the preference alone & \ref{sec:procedure} \\
$e$, $t$ & Energy and latency of a prediction & \ref{sec:objective} & $\pi_2$ & Policy that uses the preference and input length & \ref{sec:procedure} \\
$J_s$, $F_s$ & Cost of a path without and with a prediction & \ref{sec:objective} & $\pi_3$ & Proposed dispatcher, which predicts length if useful & \ref{sec:procedure} \\
\bottomrule
\end{tabular*}
\end{table}

\subsection{Platforms and Profiles}
\label{sec:platform}

Since the choice between two targets depends on their relative delay and energy rather than on the type of either one, we keep one NPU and vary the processor paired with it. Table~\ref{tab:setup} lists the targets. The NPU is a Mobilint MLA100 PCIe card that attaches to a Jetson AGX Orin platform, which provides the embedded GPU and the ARM CPU, and to a desktop-class x86 host. We profile the GPU in MAXN mode, where the governor moves its clock between 306 and 1,300\,MHz, and with its clock pinned at 408\,MHz. The two GPU settings are one processor under two operating conditions, and we refer to each of the four configurations as a pair. In the median, the paired processor takes 0.29 to 4.3 times the delay of the NPU and 2.0 to 26 times its energy.

\begin{table}[!ht]
\centering
\caption{Hardware and software setup.}
\label{tab:setup}
\footnotesize
\setlength{\tabcolsep}{1pt}
\renewcommand{\arraystretch}{1.0}
\begin{tabular}{@{}>{\raggedright\arraybackslash}m{56pt}>{\centering\arraybackslash}m{74pt}>{\centering\arraybackslash}m{78pt}>{\centering\arraybackslash}m{102pt}>{\centering\arraybackslash}m{74pt}@{}}
\toprule
Target type & Embedded GPU & ARM CPU & x86 CPU & NPU \\
\midrule
Processor & Jetson Orin GPU & Cortex-A78AE\,$\times$12 & Intel Core Ultra 7 265K, 8 threads & Mobilint MLA100, one of eight cores \\
\midrule
Runtime & llama.cpp & llama.cpp & llama.cpp & qb Runtime 1.4.0 \\

Backend & CUDA & CPU & CPU & Proprietary \\

Quantization & Q8\_0 & Q8\_0 & Q8\_0 & INT8 \\
\bottomrule
\end{tabular}
\end{table}

We evaluate the 1B and 3B Llama 3.2 Instruct models \cite{llama32_2024} and the 1.7B and 4B Qwen3 models \cite{qwen3_2025}. The NPU runs them in its default single-core mode, and their compiled models allocate a cache of 16,384 tokens, except that of 1B on the Orin, which allocates 4,096 tokens. Energy is measured with the four power rails of the Orin and the board sensor of the NPU, which both include the memory, and with the RAPL package counter of the Core Ultra, which does not. The rails are read at least 160 times and the board sensor at least 20 times per second. We count only the active power above the idle reading of each sensor with the model loaded, since a platform that stays powered between requests, such as a robot or field equipment in continuous operation, draws the idle power whichever path runs. The energy of the NPU path is taken from the board sensor alone, because the host rails of the Orin add only 1.6\% to it over 403 requests of Llama-3.2-3B and the RAPL reading of the x86 host does not rise consistently.

Profiles are measured on a fixed text that contains no test prompt. Prefill is measured three times at each of 15 input lengths and decoding once at each of 12 KV-cache lengths, both up to 3,000 tokens, which covers the longest test input of 1,971 tokens and the 512-token generation cap. The dispatcher interpolates the profiled costs linearly and does not fit a cost formula.

\begin{figure}[t]
\centering
\includegraphics[width=\linewidth]{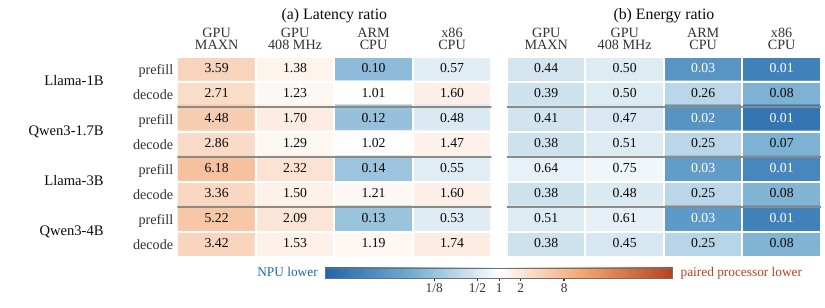}
\Description{Two heat maps of the ratio of NPU cost to the paired processor's cost, latency on the left and energy on the right, for four models in rows split into prefill and decoding, and four paired processors in columns.}
\caption{Ratio of the NPU to the paired processor in latency and energy at 500 input and 100 output tokens.}
\label{fig:motivation}
\end{figure}

No target has the lowest latency and energy in both phases. Fig.~\ref{fig:motivation} compares the profiled latency and energy of the NPU with those of each paired processor. The GPU is faster than the NPU in both phases and consumes more energy. The NPU outperforms both CPUs only in prefill, at a lower energy in both phases.

Each pair offers all four paths, with the paired processor as target $A$, the NPU as target $B$, and the model loaded on both before serving. The cost of a split path combines the phases measured on the two targets with the KV-cache transfer, which extracts the cache, converts it, and loads it on the other target. Since the NPU compiler stores keys and values in another channel basis, the conversion applies one affine transform per layer to each, fitted by least squares on the caches that both backends produce for 39 to 61 training prompts per model. A split path needs only the cache of the input tokens on the other target, and the transfer cost is computed for this length. The current NPU runtime, however, loads the whole allocated cache even for a short input. Since this is a limit of the runtime rather than of split execution, Section~\ref{sec:split} evaluates it separately. Extraction and conversion are measured on the Orin GPU for Llama-3.2-1B and Qwen3-4B, and the same times are used for the other pairs and for the transfer from the NPU. For the other two models they are scaled from Qwen3-4B by the number of layers, because the three have the same cache size per layer. Loading follows the measured bandwidth of the NPU, since its time is linear in the cache size. The energy of extraction and conversion is computed with the prefill power of the paired processor, and the loading energy with the prefill power of the NPU. When executed on the MAXN pair, extraction and conversion stay within about 20\% of the assumed delay in total and draw less than half of the assumed power.

The profiles give the cost of each path on a grid of 15 input-length bins up to 2,560 tokens and 13 output lengths from 1 to 512 tokens, sampled more densely at short lengths. We sweep 41 values of $w$ from 0.10 to 0.90 and $\gamma\in\{0,1,2\}$, where $\gamma=2$ emphasizes subsequent generation, yielding 123 preferences. We call one preference on one pair with one model a state, which gives 1,968 states over the 16 combinations of pair and model.

\section{Related Work}
\label{sec:related}

\subsection{Inference on Heterogeneous Processors}

The existing work falls into four categories: measurement studies, heterogeneous runtimes, profile-based selection, and phase-disaggregated systems.

A measurement study on mobile devices characterizes how the efficiency of prefill and decoding varies across CPUs, GPUs, NPUs, and inference frameworks \cite{npuready2026}. On its phones, decoding on the NPU can take two to four times the energy of the CPU or the GPU, whereas our discrete NPU takes at most about half the active decoding energy of each paired processor. The processors should therefore be measured on each platform. Another study of 11 language models on two single-board computers finds that no configuration of a Jetson Orin Nano GPU maximizes both performance and energy efficiency \cite{abstreiter2026}, a trade-off that we examine between processors.

Heterogeneous runtimes use mobile processing resources to accelerate inference \cite{heteroinfer2025}. The llm.npu runtime runs most of prefill on the NPU and decodes on the CPU, and at similar prompt lengths its mean speedup over a GPU runtime shrinks from 1.7 to 1.1 times when the output grows from at most 5 to at least 35 tokens \cite{xu2025llmnpu}. Resource managers for embedded systems select processing elements and voltage-frequency settings \cite{medea2025}. HeteroMosaic splits operators and overlaps micro-batches across the integrated GPU and the NPU with a schedule tuned on measured traces \cite{heteromosaic2026}. These systems improve efficiency for a fixed objective, not for a changing preference.

Profile-based selection uses offline profiles to choose execution settings from information available at request arrival. FlexInfer uses a performance estimator calibrated by offline profiling to select CPU-only, offloading-based GPU, or partitioned execution for each phase. Its inputs include user-specified input and output lengths and batch size \cite{flexinfer2025}. CORE precomputes CPU and GPU frequency settings per device-model pair, for five prefill-length ranges and one decoding length, and applies them at runtime \cite{core2026}. Neither predicts output length. ELLIE adds an output-length prediction for every prompt before choosing among GPU, NPU, and split plans \cite{ellie2025}. These systems do not determine where a prediction is worth its cost.

Phase-disaggregated systems place prefill and decoding on different resources and manage the associated communication \cite{kvcache2}. Mix-or-Split routes each request among cloud, edge, and a cloud-prefill and edge-decode split \cite{mixorsplit2026}. These systems optimize under latency targets. 

\subsection{Predictions in Serving Decisions}

The existing approaches cover length-aware serving, length prediction, and cost-aware prediction.

Length-aware serving uses predicted output lengths to allocate memory \cite{S3}, order jobs \cite{SSJF}, or route requests to server pools \cite{DynamoLLM}. TAILOR routes each request by its predicted output length and device availability, choosing among pre-deployed edge partitions or a cloud fallback \cite{tailor2026}. LiPER replaces generative length prediction with a bucket classifier to reduce prediction cost in heterogeneous scheduling, and it still predicts for every request \cite{liper2026}.

A length-based SLM dispatcher for a pair of on-device accelerators derives a preference-dependent output-length threshold $\tau$ from a weighted energy-delay objective and trains a $\tau$-conditioned classifier to place each request on one side of it \cite{lengthdispatch2026}. That work observes that outside a middle range of the energy-delay weight one target is optimal for nearly every request and a static assignment is more effective than its classifier. We derive this range from the tie weight in Section~\ref{sec:char}, and Section~\ref{sec:baseline} shows that even a range fitted to each pair, model, and $\gamma$ loses more than the map. A single threshold between two single-target paths cannot express a split path or a second change of the optimal path as output length grows.

RT-LM predicts output length from input uncertainty and offloads requests above a threshold to the CPU \cite{rtlm2023}. TRAIL recycles embeddings of the serving model during decoding to predict the remaining length \cite{trail2025}. Since the dispatcher chooses the whole path before prefill, its length predictor can read only the prompt.

In decision analysis, information is worth acquiring only when the improvement in the decision it enables exceeds its cost \cite{howard1966voi}. Methods for cost-sensitive feature acquisition learn a policy that weighs the benefit of additional information against its acquisition cost for each instance \cite{aronsson2025afa}. In queueing, SkipPredict counts prediction cost either as an external cost or as server time. It requests an expensive prediction only for jobs that a low-cost prediction marks as long, and its alternative DelayPredict skips prediction only for jobs that finish within a fixed service limit \cite{skippredict2024}.

\begin{table}[t]
\caption{Comparison with the related approaches.}
\label{tab:related}
\centering
\scriptsize
\setlength{\tabcolsep}{2pt}
\begin{tabular*}{\linewidth}{@{\extracolsep{\fill}}llllllc@{}}
\toprule
  & & Processor of & Input & Output & Objective & Prediction \\
Method & Setting & each phase & length & length & or target & cost weighed \\
\midrule
HeteroInfer \cite{heteroinfer2025} & On-device & Both & Used & Not used & Fixed & No prediction \\
FlexInfer \cite{flexinfer2025} & Server & Could differ & Used & Given by user & Fixed & No prediction \\
Splitwise \cite{kvcache2} & Server & Could differ & Distribution & Distribution & Latency target & No prediction \\
Mix-or-Split \cite{mixorsplit2026} & Edge-cloud & Could differ & Used & Maximum given & Latency target & No prediction \\
\midrule
SSJF \cite{SSJF} & Server & Same & Not used & Predicted always & Fixed & No \\
S3 \cite{S3} & Server & Same & Not used & Predicted always & Fixed & No \\
LiPER \cite{liper2026} & Server & Same & In predictor & Predicted always & Fixed & No \\
DynamoLLM \cite{DynamoLLM} & Server & Same & Used & Predicted always & Latency target & No \\
SkipPredict \cite{skippredict2024} & Queue & Single server & Not used & One bit, size if long & Fixed & Yes \\
ELLIE \cite{ellie2025} & On-device & Could differ & Used & Predicted always & Selectable & No \\
Length-based \cite{lengthdispatch2026} & On-device & Same & Used & Side of $\tau$ always & Weighted & No \\
\midrule
\textbf{Ours} & \textbf{On-device} & \textbf{Could differ} & \textbf{Used} & \textbf{Predicted if useful} & \textbf{Weighted} & \textbf{Yes} \\
\bottomrule
\end{tabular*}
\end{table}

Table~\ref{tab:related} compares representative approaches. Those that allow different processors for prefill and decoding use input length, a length supplied with the request, or the length distribution of the workload, and only ELLIE among them predicts output length. Among the methods that predict, only SkipPredict weighs the cost of the prediction, and it still makes a one-bit prediction per job. Our regime map determines offline from execution profiles where a prediction could be worth its cost, adding no model and almost no cost at dispatch time.

\section{Characterization}
\label{sec:char}

\subsection{Information Regimes}
\label{sec:regimes}

The information a dispatcher needs depends on how the costs of two paths compare. When one path has lower energy and lower delay in both phases, it is cheaper for every request under every preference. Otherwise, the optimal path depends on the preference, and also on the request lengths when the cost ratio of the two paths differs between prefill and decoding. When one target is cheaper for prefill and the other for decoding, a split path can run each phase on its cheaper target, provided that the gain exceeds the transfer cost.

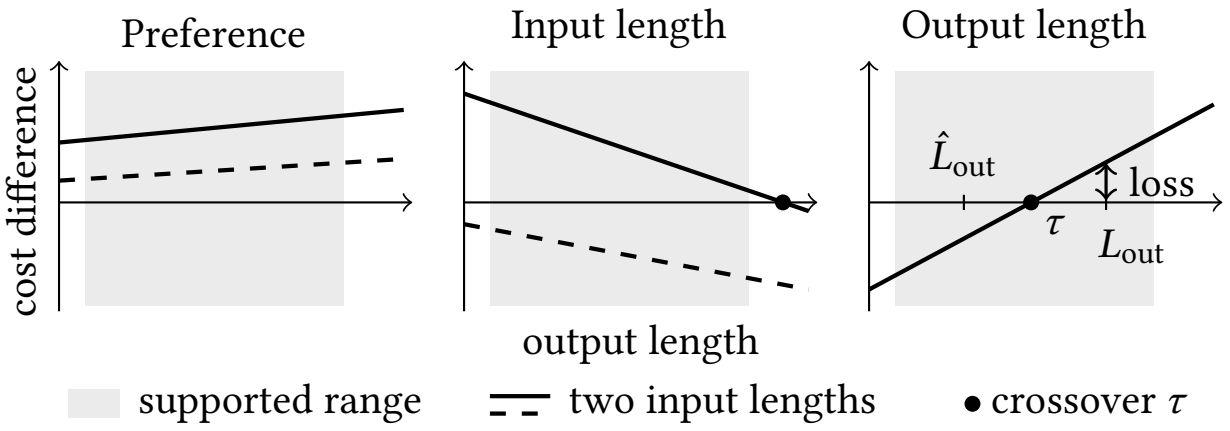
\begin{figure}[t]
\centering
\begin{tikzpicture}[x=0.57cm,y=0.72cm,font=\footnotesize]
  \foreach \o/\lab in {0/{Preference}, 4.7/{Input length}, 9.4/{Output length}} {
    \fill[black!8] (\o+0.3,-0.95) rectangle (\o+3.3,1.2);
    \draw[->] (\o,0) -- (\o+4.1,0);
    \draw[->] (\o,-1.0) -- (\o,1.3);
    \node[above] at (\o+1.8,1.25) {\lab};
  }
  \node[rotate=90,anchor=south] at (-0.05,0.1) {cost difference};
  \node[below] at (6.75,-0.95) {output length};
  \fill[black!8] (0.1,-1.98) rectangle (0.7,-1.72); \node[right] at (0.7,-1.85) {supported range};
  \draw[thick] (5.0,-1.78) -- (5.7,-1.78); \draw[thick,dashed] (5.0,-1.94) -- (5.7,-1.94); \node[right] at (5.7,-1.85) {two input lengths};
  \fill (10.6,-1.85) circle (1.5pt); \node[right] at (10.6,-1.85) {crossover $\tau$};
  \draw[thick] (0,0.55) -- (4.0,0.85);
  \draw[thick,dashed] (0,0.2) -- (4.0,0.4);
  \draw[thick] (4.7,1.0) -- (8.7,-0.08);
  \draw[thick,dashed] (4.7,-0.2) -- (8.7,-0.8);
  \fill (4.7+3.7,0) circle (1.5pt);
  \draw[thick] (9.4,-0.8) -- (13.4,0.9);
  \fill (9.4+1.88,0) circle (1.5pt) node[below right=-1pt] {$\tau$};
  \draw (9.4+1.1,-0.07) -- (9.4+1.1,0.07) node[above] {$\hat L_{\mathrm{out}}$};
  \draw (9.4+2.75,0.07) -- (9.4+2.75,-0.07) node[below,xshift=5pt] {$\lout$};
  \draw[<->,semithick] (9.4+2.75,0.02) -- (9.4+2.75,0.36);
  \node[right] at (9.4+2.8,0.19) {loss};
\end{tikzpicture}
\Description{Three panels sketching the cost difference between two paths over output length, with solid and dashed lines for two input lengths: one where a single path is cheaper at both input lengths, one where the cheaper path differs between the input lengths but not within the output-length range, and one where the sign changes within the output-length range and the choice needs output length.}
\caption{Information regimes of a choice between two paths.}
\label{fig:regimes}
\end{figure}

Fig.~\ref{fig:regimes} shows the resulting regimes. The dispatcher can decide from input length when the cheaper path differs between input lengths and the crossover lies outside the supported output range. It needs output length only when the crossover lies inside that range.

The relative delay and energy of the paths determine at which preferences the request lengths matter. Since the profiles give this delay and energy, these preferences are known before any request is served. For one combination of input and output length, let $E(u)$ and $D_\gamma(u)$ denote the energy and the weighted delay of a path $u$. Setting the objectives of Equation~\eqref{eq:wedp} equal for two paths $u$ and $v$ gives their tie weight in Equation~\eqref{eq:tie}.
\begin{equation}
 w_{\mathrm{tie}}(u,v)=\frac{\ln\bigl(E(u)/E(v)\bigr)}{\ln\bigl(E(u)/E(v)\bigr)-\ln\bigl(D_\gamma(u)/D_\gamma(v)\bigr)}.
 \label{eq:tie}
\end{equation}
It lies between 0 and 1 only where one path is faster and the other consumes less energy, and the faster path is then cheaper above it. The tie weight changes with the request lengths. For two paths, one faster and the other lower in energy at every length, the cheaper one therefore changes with the request inside the range between their lowest and highest tie weight. Outside this range, one of them serves every request. Since $\ln J_s(u)=(1-w)\ln E(u)+w\ln D_\gamma(u)$ is linear in $w$, the cheapest of any number of paths follows the lower envelope of these lines and changes only at the tie weights of paths that are neighbors on it. With more paths, a third one could be the cheapest at every length inside such a range, and the map therefore compares all paths directly. At one input length, the tie weights over the output lengths show whether the dispatcher needs output length.

\subsection{Dispatch Regimes}
\label{sec:sweep}

\begin{figure}[t]
\centering
\begin{tabular}{@{}c@{\hspace{8pt}}c@{}}
\begin{tabular}[c]{@{}c@{}}
\includegraphics[width=0.51\linewidth,trim={0 0 0 8.5},clip]{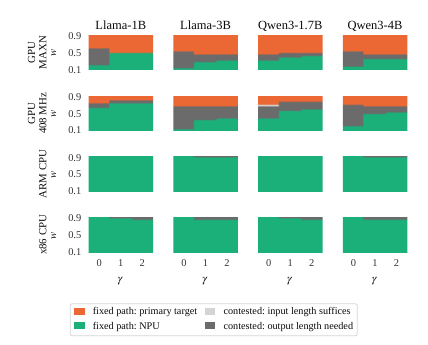} \\[2pt]
\footnotesize (a) Regimes by target pair and model
\end{tabular} &
\begin{tabular}[c]{@{}c@{}}
\includegraphics[width=0.42\linewidth]{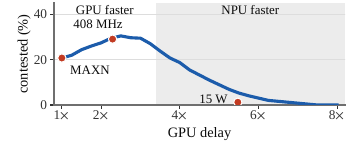} \\[-2pt]
\footnotesize (b) Slowdown of the GPU \\[2pt]
\includegraphics[width=0.42\linewidth]{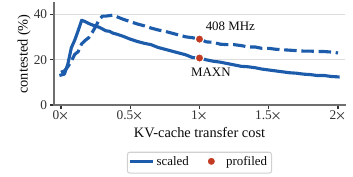} \\[-1pt]
\footnotesize (c) Cost of the KV-cache transfer
\end{tabular}
\end{tabular}
\Description{Left: grid of stacked area maps over gamma and w, one per target pair and model, colored by the fixed path or by the information that decides the path in each contested state. Top right: share of contested states over the factor by which the GPU delay is scaled. It rises to a peak at 2.5 times and falls to zero at 7.5 times, and the measured GPU settings follow this trend. Bottom right: share of contested states on the two GPU pairs over the factor by which the transfer cost is scaled. As the cost falls from the profiled value to zero, the share first rises and then falls below its initial value.}
\caption{Dispatch regimes on the evaluated platforms.}
\label{fig:regime-map}
\end{figure}

The preference alone decides the path in 67\% of the states. Fig.~\ref{fig:regime-map}(a) shows the regimes of the four pairs and the four models. In 1,312 of the 1,968 states, one path is cheapest at every length combination of the grid. We call these states settled. The others are unsettled, because their cheapest path changes with the request. In 381 of them, one path still stays within 1\% of the per-request optimum, as measured by the gap of Equation~\eqref{eq:normalized_gap} over the grid. No path does so in the remaining 275 states, which we call contested. Of these, 245 are on the two GPU pairs. Input length alone decides the path in only 2 contested states, and in 51 others, every test request needs output length. In the remaining 222, input length decides the path of some test requests, and only the other requests need output length.

These regimes follow the tie weights. At every length combination of the evaluated pairs, the paired processor is either the faster target of a trade-off or worse than the NPU in both delay and energy. In the latter case the NPU is cheaper at every weight, and we use a tie weight of 1. The ranges between the lowest and the highest tie weight of neighboring paths show in all but one of the 1,968 states whether the cheapest path changes, and each of the 275 contested states lies in such a range. Most of them, 249, lie in the range of the two single-target paths. The other 26, all at $\gamma=0$ on the GPU pairs, lie where the NPU-only path ties with the split path that runs prefill on the GPU. In these states the NPU decodes almost every request, and a GPU prefill is worthwhile only for a long output, because its additional energy is then a small share of the request.

The tie weight of the single-target paths also explains the differences among the pairs. In MAXN mode, the GPU path takes 0.29 times the delay of the NPU path and consumes 2.6 times its energy in the median, and the two tie at $w=0.43$. At 408\,MHz these ratios are 0.68 and 2.0. The lower clock reduces the delay advantage of the GPU more than its energy overhead, which moves the median tie weight to 0.65 and widens its range. More states are therefore contested at the lower clock, 143 versus 102. On the ARM and x86 pairs, the NPU path consumes far less energy than the CPU path at every length, and at $\gamma=0$ it is also faster. The CPU path ties only from $w=0.82$, and output length matters only at these weights with $\gamma\geq1$.

We next examine whether a slower GPU needs dispatch more or less. Fig.~\ref{fig:regime-map}(b) scales only the GPU delay in the MAXN profiles of the four models, with the energy unchanged. As the GPU slows down, its delay advantage decreases, and the contested states rise to a peak at 2.5 times the delay, where the GPU is still faster at nearly every length. They then fall as the NPU becomes the faster target at more lengths. From 7.5 times the delay, no contested state remains. The measured settings at 408\,MHz and in MODE\_15W, the 15\,W power mode of the Orin, follow this trend. MODE\_15W lies below the curve at the same completion delay because it slows prefill more than decoding. The need for dispatch is therefore largest shortly before the GPU loses its delay advantage.

The cost of the KV-cache transfer has a similar effect. Fig.~\ref{fig:regime-map}(c) scales its delay and energy together on the two GPU pairs. As the transfer becomes cheaper, the split path with GPU prefill first competes with the single-target paths in more states, and the contested states increase. They then decrease, because this path alone is sufficient in many of them. In both cases, the need for dispatch is largest while several paths remain competitive over different request lengths.

A designer can narrow down the contested states before profiling the full grid, from profiles at only four length combinations, the shortest and the longest input with the shortest and the longest output. This is because the tie weight takes its extreme values at these lengths when it rises or falls monotonically with each of them. The cheapest of the four paths differs among the four combinations in 628 states, which include all 275 contested ones. This screening therefore excludes 68\% of the states. Of the excluded states, 1,312 are settled. In the other 28, another path is cheapest only between the four combinations, and the path that is cheapest at these four still stays within 1\%. The full grid is then needed only where the deployment supports one of the remaining states. When only the initial delay is considered, no such state remains on the two CPU pairs, which take the longest to profile, up to 44 minutes per model. A deployment that supports every preference, however, needs the full grid for 14 of the 16 combinations of pair and model. A stricter criterion needs more points, because the four combinations miss 4 of 344 contested states at 0.5\% and none at 2 or 5\%. The same holds if the cost of a processor changes abruptly inside the length range, such as with another compute kernel, or if the faster target of the trade-off changes with the lengths.

\subsection{Latency Budget}
\label{sec:budget}

We next quantify what a prediction may cost when output length decides the path. A change of the optimal path alone does not justify a prediction, whose cost can exceed the saving. The dispatcher does not use the 1\% criterion above, which ignores this cost. Even the exact output length is worth its cost only if Equation~\eqref{eq:acquire_flag} holds, where $u_0$ is the path with the smallest gap over the sampled output lengths at the state and the input length of the request. The left side chooses the cheapest path at each output length with the cost of the prediction included, and the right side keeps $u_0$.
\begin{equation}
 \sum_{\lout}\min_uF_s(u)<\sum_{\lout}J_s(u_0).
 \label{eq:acquire_flag}
\end{equation}
To first order, the prediction is worth its cost when the relative delay and energy that it adds to the request, weighted by $w$ and $1-w$, are smaller than the gap of $u_0$. We call the latency at which both sides are equal the latency budget of a prediction. We compute it numerically from the profiles for each state and input length, with the active power of the predictor in Section~\ref{sec:predictor}, 3\,W on the Orin and 30\,W on the x86 host. When output length changes the cheapest path, the median budget over the test requests of Section~\ref{sec:setup} is 17 and 44\,ms on the MAXN and 408\,MHz pairs and 39 and 48\,ms on the ARM and x86 pairs. The budget varies widely, on the MAXN pair from below 1 to 277\,ms between the 10th and the 90th percentile. It grows with the delay and energy of a request, as with a larger model, a longer output, or a lower clock.

\section{Regime-Aware Dispatcher}
\label{sec:scheme}

\subsection{Dispatcher Architecture}

\begin{figure}[ht]
\centering
\includegraphics[width=0.48\linewidth,trim={0 4 0 4},clip]{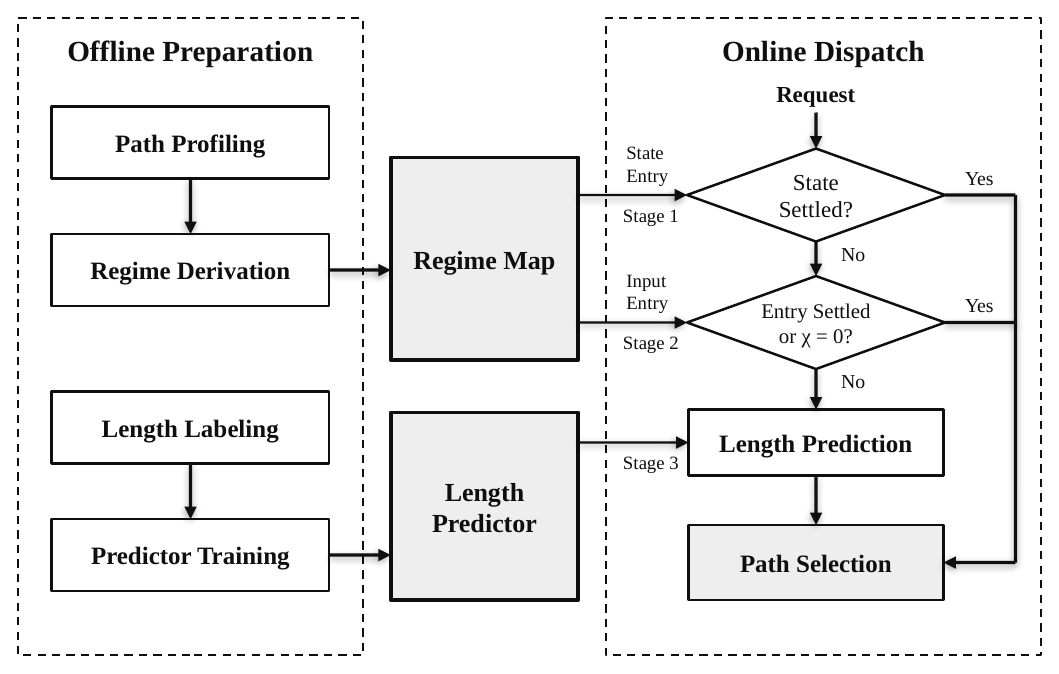}
\Description{Block diagram of the dispatcher: profiles build the regime map offline, and at runtime each request passes through up to three dispatch stages before execution on the chosen path.}
\caption{Overview of regime-aware dispatch.}
\label{fig:system-architecture}
\end{figure}

Fig.~\ref{fig:system-architecture} shows the two parts of the proposed dispatcher, the regime map prepared offline and the dispatch procedure run online. The design follows from the characterization. Since the preference alone decides the path in most states, it is checked first, then the input length, and the output length is predicted only where this could be worth the cost.

Before the full profiling, the screening of Section~\ref{sec:sweep} can narrow down the preferences that may need the map. Offline, regime derivation then converts execution-cost profiles of the paths into the map, and predictor training fits an output-length predictor to the lengths the SLM generates.

\subsection{Regime Map}
\label{sec:map}
The regime map records where one path suffices and which path it is. For a path kept over a set of length combinations, we compute the gap of Equation~\eqref{eq:normalized_gap} on the costs of Section~\ref{sec:platform} and call it the profiled gap. The map builds two tables from it, one by state and one by input length.

The state-level table covers the whole grid. For each state it stores the path with the smallest profiled gap and marks whether the state is settled. This table shows a designer before deployment what the platform should provide. When all supported preferences lie in settled states, the platform needs no predictor and, where one target serves them, no second copy of the model. At dispatch, the input-length table alone would return the same path in a settled state.

The input-length table serves the unsettled states. It groups input lengths into bins, each represented by its midpoint, and the entry of a bin covers the sampled output lengths at that input length. An entry stores the path with the smallest gap over these lengths and is settled if this path is cheapest at all of them. The two tables therefore reproduce the regimes of Section~\ref{sec:regimes}, and only an entry with a crossover inside the output range stays unsettled.

Since the cost of a given predictor depends only on input length, the input-length entry also decides whether output length is worth predicting. The flag $\chi$ of an entry is set when Equation~\eqref{eq:acquire_flag} holds for the predictor in use and the stored path $u_0$. On the profile, the saving with the exact output length serves as an upper bound for any prediction \cite{howard1966voi}. An expensive predictor may cost more than it recovers even where the flag is set.

Building the map needs the profiles and the range of output lengths of a deployment. It does not need their distribution, because the sums in Equation~\eqref{eq:acquire_flag} weight every sampled output length equally. An entry for any other preference can be computed from the same profiles. Since a map holds only for the operating condition of its profiles, one map is prepared per condition, and the dispatcher reads the current one. Only the flag is recomputed when the predictor or the processor that runs it changes.

\subsection{Dispatch Procedure}
\label{sec:procedure}
Algorithm~\ref{alg:request} gives the dispatch procedure, which we denote by $\pi_3$. Stages~1 and~2 look up the stored path of a request, first in the state-level table and then, for an unsettled state, in the input-length table, and return it unless the input-length entry is unsettled and its flag is set. In that case, Stage~3 predicts $\hat L_{\mathrm{out}}$ before prefill from the formatted prompt $x$ with system instructions and chat template, and the dispatcher selects the path with the lowest $F_s$ on the profile at $(\lin,\hat L_{\mathrm{out}})$. The policy $\pi_1$ stops after Stage~1 and always returns the state-level path, and $\pi_2$ stops after Stage~2 and returns the input-length entry in unsettled states.

\begin{algorithm}[t]
\caption{Request dispatch using the regime map.}
\label{alg:request}
\begin{algorithmic}[1]
\REQUIRE prompt $x$, input length $\lin$, preference $s$
\ENSURE execution path $u\in U$
\STATE $(u,\text{settled})\gets$ state-level table at $s$
\IF{settled}
  \STATE \textbf{return} $u$
\ENDIF
\STATE $(u,\text{settled},\chi)\gets$ input-length table at $(s,\text{bin of }\lin)$
\IF{settled \textbf{or} $\chi=0$}
  \STATE \textbf{return} $u$
\ENDIF
\STATE $\hat L_{\mathrm{out}}\gets$ Stage-3 predictor on $x$, clipped to the supported range
\STATE \textbf{return} $\argmin_uF_s(u)$ on the profiles at $(\lin,\hat L_{\mathrm{out}})$
\end{algorithmic}
\end{algorithm}

The first two stages take at most 0.03\,ms each. Only the requests that reach Stage~3 pay the prediction cost, which covers the prediction and the comparison of the paths on the profile.

\subsection{Stage-3 Length Predictor}
\label{sec:predictor}
Stage~3 accepts any length predictor that reads the prompt before prefill. The prediction cost is added to every path and, since the objective is a product, could change their order. Stage~3 therefore ranks the paths by $F_s$. Exact token counts are not needed, because a length error adds cost only when a crossover $\tau$ lies between the estimate and the realized length, as Fig.~\ref{fig:regimes} marks. Since the two paths cost the same at the crossover, an error near it changes the path but adds little cost. We therefore evaluate predictors by the resulting path cost, not by length error.

On the CPU of the Orin, the encoders that server scheduling uses as length predictors take far longer than the latency budget, as Section~\ref{sec:predictors} shows. We therefore use a small default predictor as an example that fits this budget without a free accelerator. Because the path is selected before prefill, the predictor uses the SLM's input embeddings, as in ELLIE \cite{ellie2025}, rather than prefill hidden states. Its feature is the mean of the input embeddings of the $\lin$ tokens of the formatted prompt $x$. It requires no Transformer forward pass, and its cost grows with $\lin$.

A model-specific multilayer perceptron (MLP) predicts $\log(1+\lout)$ from the mean embedding and contains at most 0.41\,M parameters for the evaluated SLMs. Inverting this transform gives $\hat L_{\mathrm{out}}$, clipped to the supported range. At runtime the predictor needs only the quantized token-embedding table, which the inference backend already holds, and weights of under 2\,MB. It predicts a length rather than a target, and the same estimate serves different target pairs and preferences.

\section{Evaluation}
\label{sec:experiments}

We evaluate whether a profile-based map selects low-cost paths for the test requests and whether per-request selection keeps its benefit after the cost of the dispatcher. Every test request is measured end to end on each target, and split paths are composed as in Section~\ref{sec:platform}. We call the resulting path costs the trace, on which all policies are compared. The cost of a policy is that of its selected paths plus the measured cost of its predictions. The dispatcher is also executed on the Orin, where the cost stays close to this trace.

\subsection{Experimental Setup}
\label{sec:setup}

We evaluate the four pairs and the four models on one workload, which covers short and long inputs with short and long outputs, since the regimes depend on both lengths. It consists of 5,744 prompts from 27 public datasets, which Table~\ref{tab:datasets} lists by task type, from short-answer question answering (QA) to document summarization. Long-context samples obtained through LongBench \cite{longbench2024} are truncated at sentence boundaries to prompt budgets of 600 to 1,800 tokens, and WildChat conversation prompts \cite{zhao2024wildchat} are retained at 100 to 1,950 tokens. All four models share a random split into 4,020 training, 574 validation, and 1,150 test prompts. The 163 test prompts that also appear in the training or validation split are excluded, which leaves 987 test prompts. Of these, 105 share a passage of 200 characters with a training or validation prompt.

\begin{table}[t]
\caption{Prompts of the workload by task type.}
\label{tab:datasets}
\centering
\scriptsize
\setlength{\tabcolsep}{4pt}
\begin{tabular*}{\columnwidth}{@{\extracolsep{\fill}}llr@{}}
\toprule
Task type & Datasets & Prompts \\
\midrule
Short-answer QA & BoolQ, CommonsenseQA, CoQA, GSM8K, MS MARCO, PIQA, SQuAD, SQuAD2, TriviaQA & 2,436 \\
Intent and dialogue & BANKING77, CLINC150, Emotion, MultiWOZ & 911 \\
Open-ended generation & Alpaca, ELI5, FLAN, OpenAssistant, WildChat, WritingPrompts & 906 \\
Long-document QA & 2WikiMultihopQA, HotpotQA, MultiFieldQA-en, NarrativeQA & 852 \\
Document summarization & GovReport, Multi-News, QMSum, XSum & 639 \\
\bottomrule
\end{tabular*}
\end{table}

Each model generates its reference outputs with greedy FP16 inference of up to 512 tokens, which at most 9\% of the test requests reach, and without a thinking mode. The two targets of a pair run copies from different quantization methods, Q8\_0 in llama.cpp and INT8 in the NPU compiler, which can generate different text for the same prompt. We therefore control the output length, and every path decodes exactly the reference output length of each request.

We compare the paths by cost alone, which assumes that they answer a request equally well. For Llama-3.2-3B, the GPU-only path, the NPU-only path, and the split path with GPU prefill are each correct in about 56\% of the 503 test requests whose correct option, number, or phrase is known. The 95\% confidence intervals of the paired differences place the split path at most two points below either single-target path, and it agrees with either of them on whether the answer is correct at least as often as the two agree with each other. The wording differs more. In terms of ROUGE-L, a split path is about as close to a single-target path as the two single-target paths are to each other.

Unless otherwise noted, all results use a map built on the profiles of Section~\ref{sec:platform}, the reference output lengths, and active energy, which is divided between the phases of a request by their profiled power and measured delay. Requests are measured consecutively, which keeps the GPU from idling, and the KV-cache transfer moves the cache of the input tokens. Results for a single model use Llama-3.2-3B, which has the most contested states. When 43 requests are repeated five times on the Orin, the energy of a request varies by about 1\% in the median, and the mean power stays within 4.0\% of that of sustained execution.

We compare policies state by state, because each request is served in one state and the share of requests in each state depends on the deployment. For each policy we report the largest gap over the evaluated states, which we call the worst gap, and the 99th percentile over these states, denoted by P99, which shows whether large losses are limited to a few states. Since the gap of Equation~\eqref{eq:normalized_gap} is a ratio of summed costs, expensive requests account for most of it. We therefore also report the mean per-request loss, which averages the relative cost of each request above its own optimum. Because the states reuse the same test requests, we obtain 95\% confidence intervals by resampling the prompts 1,000 times jointly for all pairs, models, and policies, with $\pi_0^\star$ chosen again each time.

We compare $\pi_3$ with the policies of Fig.~\ref{fig:policies}. The best fixed path $\pi_0^\star$ and the best single target of each state are chosen in hindsight by their total cost over the test requests, which no fixed choice made in advance can outperform. One path per mode keeps one path for $w<0.5$ and another for $w\geq0.5$, also in hindsight. The stage ablations are $\pi_1$ and $\pi_2$, where $\pi_2$ selects from input length, as profile-based selection does \cite{core2026}. The static table replaces the equal weighting of output lengths in $\pi_2$ with the distribution of the workload and chooses each entry by the training and validation prompts in that bin. Predicting for every request runs the same predictor without the map, which follows the prediction rule of ELLIE \cite{ellie2025} without reimplementing that system. As the length-based dispatcher \cite{lengthdispatch2026} suggests, the band rule predicts for every request only inside a range of $w$, which is either fixed at 0.3 to 0.7 or fitted to the contested states of each model, pair, and $\gamma$. Two closer alternatives are the map without the flag $\chi$ and, for each state in hindsight, the cheaper of $\pi_2$ and predicting for every request. The latter costs no more than any band.

The default predictor of each model has hidden layers of 128, 128, and 32 units and is trained with a smooth-L1 loss on log length, keeping the checkpoint whose chosen paths cost least on validation requests. P99 and the worst gap are computed for each of five training runs, which vary the seed and the validation split, and then averaged, whereas comparisons by state use the mean of these runs and a threshold of 0.01 points. Since a prediction runs on the CPU after the CPU has waited for the backend, we use its latency measured after 0.5\,s of idle time, which averages 10.2\,ms on the Orin and 4.6\,ms on the x86 host.

The trace is compared with an execution on the Orin in MAXN mode for Llama-3.2-3B. On the single-target paths, the summed cost of 354 requests in five states stays within 1.7\% of the trace. When all three stages run in the state $w=0.38$ with $\gamma=0$, the dispatcher selects the same path as on the trace for 88 of 90 requests, which follow a request on the GPU after 0, 1, or 5\,s in random order. With the added delay of each pause, their summed cost stays within 4\% of the trace, both with the measured loading time of the whole allocated cache and with the time for the input length, which replaces it as the trace assumes. The dispatcher itself changes the energy by at most 0.5\%.

\subsection{Evaluation Results}\label{sec:results}

\subsubsection{Optimality Gap}\label{sec:baseline}

\begin{figure}[t]
\begin{minipage}[c]{0.585\linewidth}
\centering
\includegraphics[width=\linewidth]{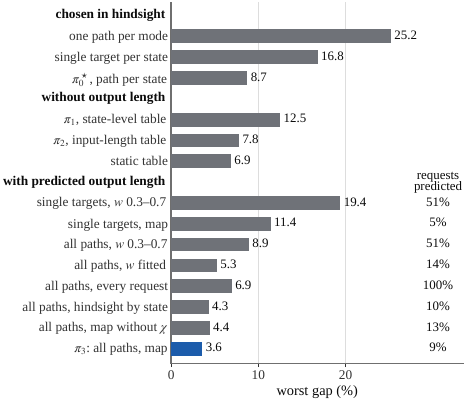}
\Description{Horizontal bars of the worst gap of fourteen policies, from 25.2 percent for one path per mode to 3.6 percent for the dispatcher.}
\captionof{figure}{Worst gap of each policy over the 1,968 states.}
\label{fig:policies}
\end{minipage}\hfill
\begin{minipage}[c]{0.385\linewidth}
\centering
\includegraphics[width=\linewidth]{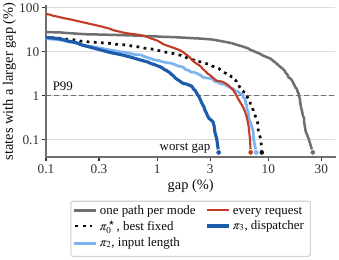}
\Description{Log-log plot of the share of states whose gap exceeds a value, for one path per energy or performance mode, the best fixed path, the input-length table, predicting for every request, and the dispatcher.}
\captionof{figure}{Distribution of the gap over the states.}
\label{fig:tail}
\end{minipage}
\end{figure}

The dispatcher $\pi_3$ achieves the smallest worst gap of all policies in Fig.~\ref{fig:policies}, 3.6\% versus 8.7\% for the best fixed path, and every other policy loses more than 4\% in at least one state. This is because $\pi_3$ uses in each state only the information that decides the path. At 95\% confidence, its margin over $\pi_0^\star$, $\pi_2$, and predicting for every request is at least 2.8 points. Its worst gap is at most 3.7\% in each training run and stays below half of that of $\pi_2$ without the 105 overlapping prompts. The dispatcher also shortens the tail in Fig.~\ref{fig:tail}, where P99 falls from 6.4 to 2.3\% and the confidence intervals of its margins over the same policies exclude zero.

Each of the other policies fails where its information does not fit the state. One path per mode sends every request of a mode to the same path and loses the most, up to 25\%. Moving the border between the modes in hindsight lowers this only to 23\%, because the cheapest path still changes with $w$ and $\gamma$ inside a mode. The input-length table $\pi_2$ distinguishes requests by their input and gives a short and a long answer the same path, which loses up to 7.8\%. Using the exact input length instead of bins, or the output lengths of the workload as in the static table, lowers this by less than one point, since no such table knows the output length of the current request. Predicting for every request obtains an estimate of this length, for which every prefill has to wait. It loses up to 6.9\% in a state where the path is already near-optimal and only the prediction adds cost. A band fitted to each model, pair, and $\gamma$ comes close to $\pi_3$ in P99, as does choosing for each state, in hindsight, the cheaper of $\pi_2$ and predicting for every request. However, the worst gaps of both exceed that of $\pi_3$ at 95\% confidence. The band predicts for more requests, because it cannot skip those whose input length already decides the path. The selection in hindsight is made only once per state, although the need for a prediction differs even among the requests of one state.

Table~\ref{tab:charged} gives the mean energy and delay behind these gaps, which sum the product of the two over the requests. In the first row, $\pi_3$ spends 86 instead of 79\,J per request and lowers the mean initial delay to 0.45\,s. Sharing the requests between two fixed paths regardless of length would take 123\,J for the same delay. In every row, $\pi_3$ needs less energy than such a mixture at the same delay, because it spends additional energy only where the length justifies it.

Per-request dispatch is worthwhile where no fixed path comes close to the optimum. The dispatcher is better than $\pi_0^\star$ in 302 of the 1,968 states, by up to 6.7 points, including 204 of the 208 in which $\pi_0^\star$ loses more than 1\%. It is worse in 146 states, by at most 1.1 points, nearly all of them states where one path already suffices and a prediction mostly adds cost. Against $\pi_2$, it gains up to 5.4 points and loses at most 0.6 points. This loss occurs because the dispatcher decides on a prediction before its error is known.

\begin{table}[t]
\caption{Energy and delay of Llama-3.2-3B at the weight where $\pi_0^\star$ is worst.}
\label{tab:charged}
\centering
\scriptsize
\setlength{\tabcolsep}{1.1pt}
\begin{tabular*}{\columnwidth}{@{\extracolsep{\fill}}lccccccccc@{}}
\toprule
& & \multicolumn{3}{c}{Gap (\%)} & \multicolumn{2}{c}{Energy (J)} & \multicolumn{2}{c}{Delay (s)} & \\
\cmidrule(lr){3-5}\cmidrule(lr){6-7}\cmidrule(lr){8-9}
Pair & $w$ & $\pi_0^\star$ & $\pi_2$ & $\pi_3$ & $\pi_0^\star$ & $\pi_3$ & $\pi_0^\star$ & $\pi_3$ & Predicted \\
\midrule
\multicolumn{10}{l}{\emph{Initial response, $\gamma=0$}}\\
Embedded GPU MAXN & 0.40 & 8.73 & 6.65 & 2.34 & 79.1 & 85.8 & 0.63 & 0.45 & 100\% \\
Embedded GPU 408\,MHz & 0.52 & 5.30 & 3.67 & 1.31 & 68.8 & 71.3 & 1.11 & 0.97 & 67\% \\
ARM CPU, x86 CPU & \multicolumn{9}{c}{settled on the NPU at every $w$} \\
\multicolumn{10}{l}{\emph{Completion, $\gamma=1$}}\\
Embedded GPU MAXN & 0.42 & 2.74 & 0.33 & 0.29 & 63.0 & 90.9 & 15.0 & 11.2 & 58\% \\
Embedded GPU 408\,MHz & 0.60 & 3.24 & 0.13 & 0.20 & 121.9 & 78.8 & 9.6 & 12.8 & 58\% \\
ARM CPU & 0.90 & 3.09 & 0.39 & 0.23 & 63.0 & 158.5 & 15.0 & 13.5 & 74\% \\
x86 CPU & 0.88 & 3.27 & 0.92 & 0.58 & 776.8 & 563.7 & 11.1 & 12.2 & 97\% \\
\bottomrule
\end{tabular*}
\end{table}

\subsubsection{Workload Analysis}
\label{sec:cost}\label{sec:genlen}

\begin{figure}[t]
\begin{minipage}[c]{0.50\linewidth}
\centering
\includegraphics[width=\linewidth]{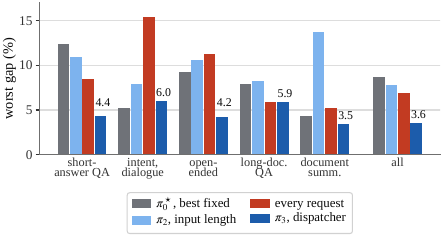}
\Description{Grouped bars of the worst gap of four policies for five task types and for all requests.}
\captionof{figure}{Worst gap by task type.}
\label{fig:workload}
\end{minipage}\hfill
\begin{minipage}[c]{0.47\linewidth}
\captionof{table}{Largest extra cost over 100 requests per model on the GPU pairs (\%).}
\label{tab:genlen}
\centering
\scriptsize
\setlength{\tabcolsep}{1.5pt}
\begin{tabular*}{\linewidth}{@{\extracolsep{\fill}}llcccccc@{}}
\toprule
& & \multicolumn{3}{c}{Policy over $\pi_3$} & \multicolumn{3}{c}{$\pi_3$ over policy} \\
\cmidrule(lr){3-5}\cmidrule(lr){6-8}
Lengths & Transfer & $\pi_0^\star$ & $\pi_2$ & Every & $\pi_0^\star$ & $\pi_2$ & Every \\
\midrule
Controlled & Input & 7.0 & 6.2 & 6.4 & 0.8 & 0.7 & 0.0 \\
Generated & Input & 7.7 & 7.9 & 6.4 & 3.8 & 3.6 & 1.3 \\
Controlled & Whole cache & 10.2 & 7.0 & 6.4 & 0.9 & 0.8 & 0.0 \\
Generated & Whole cache & 11.4 & 8.5 & 6.4 & 3.5 & 3.6 & 0.7 \\
\bottomrule
\end{tabular*}
\end{minipage}
\end{figure}

When a deployment serves mostly one task type, the request lengths of this type decide which policy loses the most, as Fig.~\ref{fig:workload} shows. Short-answer QA has answers of a few tokens and of hundreds of tokens, and no fixed path is cheapest for both. The prompts of intent and dialogue are short, and predicting for every request then adds a latency that is large relative to the initial delay. Document summaries are rarely short, and the input-length table, which weights the sampled output lengths equally, often keeps a path that is cheaper for short outputs. The worst gap of $\pi_3$ is at most 6.0\% for every type, whereas each of these policies exceeds 10\% for at least one. No policy has a smaller worst gap than $\pi_3$, except for intent and dialogue. There, the best fixed path is better by less than one point, because the midpoint of an input-length bin represents these short prompts poorly. Bins of half the width reverse this order.

The loss of the policies that never predict concentrates in short, low-cost requests, which contribute little to a sum of costs. Since the path is chosen by such a sum, the long requests determine it, even where another path is cheaper for the short ones. These policies therefore lose the most when every request counts equally. The mean per-request loss then reaches only 3.8\% for $\pi_3$, versus at least 11\% for $\pi_0^\star$, $\pi_2$, and predicting for every request.

Whether dispatch is needed also depends on the decoding speed that an application requires. At $\gamma=0$, the preference places no limit on the decoding speed of a streamed answer, which falls to 8 tokens/s for Qwen3-4B on the NPU of the Jetson pairs, and an application that prefers a faster stream sets $\gamma>0$. With $\gamma$ between 0.1 and 0.5, the worst gap of $\pi_3$ is at most 2.2\%, versus 3.2\% for $\pi_2$ and 8.7\% for $\pi_0^\star$. When an application requires a speed that only the GPU reaches, dispatch is not needed, because one path then stays within 1\% of the optimum in every state.

A generated length changes the optimal path only when it crosses $\tau$. We first let the two copies of each model generate freely for 100 requests. Their output lengths differ from the reference by at most 12 tokens in the median and by up to 126 tokens at the 95th percentile. When the length of either copy replaces the reference for all paths, the optimal path on the GPU pairs stays the same in more than 95\% of the cases, also for the requests whose length $\pi_3$ predicts.

We then let every path take the length that it generates itself and move its measured decoding delay and energy to this length along the profile. The per-request optimum now also selects the copy that stops first, which no dispatcher knows in advance, and Table~\ref{tab:genlen} therefore compares the costs of the policies directly for these 100 requests per model. In each row, the other policies have a larger extra cost over $\pi_3$ than $\pi_3$ has over them, and the 95\% confidence interval of this difference includes zero only for $\pi_0^\star$ in the second row. The last two rows use the transfer of the current runtime. With generated lengths, $\pi_3$ is more than 1\% cheaper than $\pi_0^\star$ and $\pi_2$ in about four times as many states as it is more expensive by this margin. For short answers, the gain over $\pi_2$ depends on the transfer. For the 503 requests with a known answer, it vanishes on the MAXN pair when the whole cache is transferred. Most of this cache is empty, and a short answer saves too little decoding energy on the NPU to offset the loading time. A split path is then rarely the cheapest, and $\pi_2$ selects the cheapest path for most requests.

\subsubsection{Online Execution}
\label{sec:online}
A pause before a request changes the clock of the GPU and can power it off. After a pause of about 1\,s, the GPU clock has to rise again, which adds 47\,ms to the prefill, and after about 2\,s, the GPU powers off, which adds 167\,ms. The dispatcher recognizes this condition in at most 0.6\,ms and selects the map that includes this delay, which is measured on other requests.

For Llama-3.2-3B on the MAXN pair, each of the two fixed rules loses in one state, never predicting where the output length decides the path and predicting for every request where it does not, whereas $\pi_3$ loses in neither. The policies run a common set of requests with random pauses, in which the selected path and the pause determine whether the GPU is still powered at the next request. Every cost is taken as executed, with the load of the whole cache, the energy of the host on every path, and the answer that the path generates. At $w=0.34$ with $\gamma=0$, where the output length decides the path, $\pi_2$ costs 5.4\% more than $\pi_3$ over 100 requests, with a 95\% confidence interval of 0.9 to 9.7\%, because $\pi_3$ saves energy at a slightly longer initial delay. With the map for the whole cache, $\pi_3$ predicts for only 36 of these requests and still selects the same path for all 100 as predicting for every request, whose cost is the same to within 1\% at 95\% confidence. At $w=0.74$, where the output length does not decide the path, $\pi_3$ runs no prediction and follows $\pi_2$, and predicting for every request costs 2.3\% more over 60 requests, with a 95\% confidence interval of 1.7 to 3.2\%. In a third state at $\gamma=1$, where the trace shows no difference, the three policies differ by at most 0.5\%, although $\pi_3$ still predicts for about a third of the 60 requests.

Over all 123 preferences, $\pi_3$ has the smallest worst gap on executed costs, 3.1\% on 3B and 5.2\% on 1B, versus 3.5 and 6.6\% for predicting for every request and at least 7.9\% for $\pi_0^\star$ and $\pi_2$. Of these margins, only that over $\pi_2$ on 1B includes zero in its 95\% confidence interval. For 100 requests of each model, the GPU-only and NPU-only paths and the split path with GPU prefill are executed 1\,s after another request, with the loading time for the input length, while the split path with NPU prefill, which $\pi_3$ never selects on this pair, keeps its composed cost. With the map for consecutive requests, $\pi_3$ would lose up to 14.1\%, which shows that the dispatcher should know whether the GPU was idle. With the measured loading time of the whole cache and its map, the gap of $\pi_0^\star$ rises to 18\% for both models, while that of $\pi_3$ does not increase. This is because the split path then pays the whole loading time even for a short input, whereas $\pi_3$ selects it mainly for long inputs.

\subsection{Ablation and Sensitivity Study}\label{sec:ablation}

\subsubsection{Dispatch Stages}

\begin{figure*}[t]
\centering
\includegraphics[width=0.95\linewidth,trim={0 0 0 4},clip]{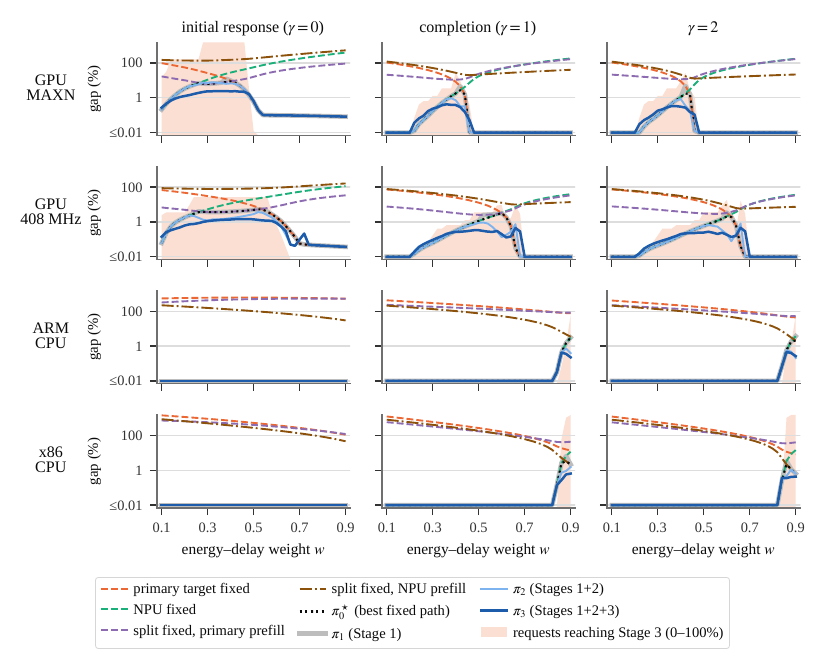}
\Description{Grid of line plots, one row per target pair and one column per gamma, showing the gap of each fixed path and policy over the energy-delay weight, with shaded bands for the share of requests reaching Stage 3.}
\caption{Gap of Llama-3.2-3B over $w$ by pair and $\gamma$.}
\label{fig:sweep}
\end{figure*}

The preferences that need a prediction form a limited range, mainly around the tie weight, that moves with the pair and $\gamma$. Fig.~\ref{fig:sweep} shades the share of requests that reach Stage~3 for Llama-3.2-3B. On the MAXN pair at $\gamma=0$, $\pi_3$ predicts for every request at $w=0.40$, near the tie weight. There, Stage~3 lowers the gap more than Stage~2 does. From $w=0.52$, $\pi_3$ predicts for no request, because one path for all requests stays within about 0.2\%. Predicting for every request then only adds cost. For Llama-3.2-1B, the same holds from $w=0.62$, where it raises the gap to as much as 6.9\%. A small change of the preference can therefore decide whether a predictor is needed at all.

\begin{table}[t]
\caption{Gap by group of states (\%).}
\label{tab:opportunity}
\centering
\scriptsize
\setlength{\tabcolsep}{2pt}
\begin{tabular*}{\columnwidth}{@{\extracolsep{\fill}}lrcccccccc@{}}
\toprule
& & \multicolumn{4}{c}{P99} & \multicolumn{4}{c}{Worst} \\
\cmidrule(lr){3-6}\cmidrule(lr){7-10}
States & $n$ & $\pi_0^\star$ & $\pi_2$ & Every & $\pi_3$ & $\pi_0^\star$ & $\pi_2$ & Every & $\pi_3$ \\
\midrule
All & 1,968 & 6.36 & 5.83 & 5.12 & 2.31 & 8.73 & 7.78 & 6.95 & 3.57 \\
\quad Kept by screening & 628 & 7.52 & 6.65 & 5.55 & 2.81 & 8.73 & 7.78 & 6.23 & 3.57 \\
\quad Excluded by screening & 1,340 & 0.49 & 0.47 & 4.85 & 0.44 & 3.96 & 4.19 & 6.95 & 2.51 \\
\midrule
$\gamma=0$ & 656 & 7.46 & 6.64 & 6.27 & 2.79 & 8.73 & 7.78 & 6.95 & 3.57 \\
$\gamma=1$ & 656 & 3.18 & 1.58 & 0.88 & 0.84 & 3.96 & 4.19 & 2.55 & 2.51 \\
$\gamma=2$ & 656 & 2.00 & 1.09 & 0.94 & 0.93 & 3.47 & 4.16 & 2.56 & 2.56 \\
\midrule
GPU MAXN & 492 & 7.85 & 6.67 & 6.45 & 2.94 & 8.73 & 7.78 & 6.95 & 3.57 \\
GPU 408\,MHz & 492 & 5.47 & 3.18 & 2.62 & 1.46 & 6.86 & 3.67 & 2.85 & 1.62 \\
ARM CPU & 492 & 2.28 & 0.59 & 2.00 & 0.43 & 3.57 & 1.96 & 2.08 & 0.87 \\
x86 CPU & 492 & 3.00 & 1.50 & 1.15 & 1.10 & 3.96 & 4.19 & 2.59 & 2.57 \\
\bottomrule
\end{tabular*}
\end{table}

\begin{figure}[t]
\centering
\includegraphics[width=0.86\linewidth]{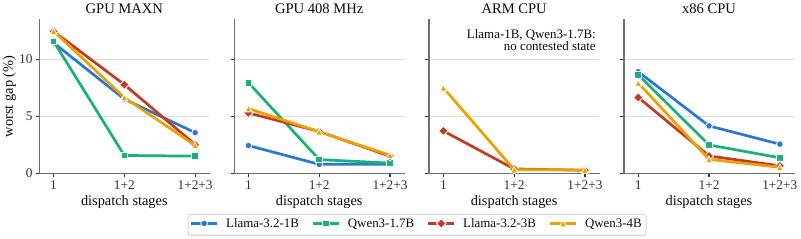}
\Description{Four panels, one per target pair, with the worst gap of the state-level table, the input-length table, and the dispatcher for each model. The gap mostly falls from stage to stage.}
\caption{Worst gap in the contested states by dispatch stage.}
\label{fig:stages}
\end{figure}

In the contested states, the pair and the model also decide which stage suffices, as Fig.~\ref{fig:stages} shows. On the CPU pairs, input length lowers the worst gap by more than half, because the CPU is slower than the NPU in prefill and its disadvantage grows with the input. This leaves less than 1\% for Stage~3 on the ARM pair, where the two targets decode at a similar speed, whereas Stage~3 still lowers the gap of 1B on the x86 pair, where the CPU decodes faster. On the MAXN pair, the GPU shortens the initial delay, which the input length determines, while its additional energy grows with every output token. Three of the four models therefore keep a worst gap above 5\% until Stage~3. For 1B at 408\,MHz, Stage~3 is not needed in these states, because the gap after Stage~2 is already below 1\%. A designer can therefore decide for each platform and model which stages to deploy.

The gain concentrates in the contested states, because one fixed path cannot serve requests on both sides of a crossover. In these states, $\pi_3$ lowers P99 from 8.1 to 3.3\%. The gain is also larger when only the initial delay is considered. In Table~\ref{tab:opportunity}, $\pi_3$ lowers the worst gap of the best fixed path by about five points at $\gamma=0$, where the split paths gain the most, and less than two at $\gamma=1$.

Predicting for every request loses most at $\gamma=0$, because the whole latency of a prediction then falls on the short initial delay. At $\gamma=1$ and 2, a prediction costs little relative to the whole answer and rarely improves path selection. Predicting for every request lowers the gap of $\pi_2$ by more than one point in fewer than 1\% of these states. Since these few states include the worst one, it still lowers the worst gap and stays within 0.1 points of $\pi_3$.

The states that the screening of Section~\ref{sec:sweep} excludes gain little from the full map. P99 of the best fixed path is only 0.5\% there. On the test requests, the gap of the path that is cheapest at the four combinations exceeds 1\% in only 6 of these 1,340 states. Applying the full map to the other states alone would therefore raise the worst gap over all states only from 3.6 to 4.2\% and leave P99 unchanged. Never predicting has the smaller worst gap in the excluded states, because a prediction rarely changes the path there, whereas predicting for every request has it in the others. The dispatcher combines both.

\subsubsection{Execution Paths}\label{sec:split}
\label{sec:comparison}
The dispatcher needs both the split paths and the map, and the split paths have the larger effect. In Fig.~\ref{fig:policies}, the band rule on the two single-target paths has a worst gap of 19.4\%. The split paths alone more than halve it, the map alone lowers it less, and both together reach 3.6\%. The split paths provide a gain that neither target reaches alone, because they combine the fast prefill of the GPU with the low decoding energy of the NPU, above all at $\gamma=0$.

The paths also matter more than the form of the prediction. Table~\ref{tab:threshold} compares five forms under the same map, without the prediction cost and the flag. Besides the output length, a classifier can predict the side of every crossover or of one threshold, which lies between any two paths, between two paths with a fixed prefill target, or between the single-target paths. As in the length-based dispatcher, these four forms use a $\tau$-conditioned classifier, which here reads the mean embedding directly. The first two forms differ slightly even with exact information, because the crossovers are stored by input-length bin. One threshold between any two paths nearly matches the exact length. A threshold between the single-target paths has a far larger worst gap even with exact information, because it excludes every split path. With the prediction cost and the flag included, the three forms that can select any two paths all reach 3.6\%. The other two exceed 7\% and come close to $\pi_2$, because they keep its stored path where the flag skips the prediction.

\begin{table}[t]
\begin{minipage}[t]{0.43\linewidth}
\caption{Worst gap by prediction form (\%).}
\label{tab:threshold}
\centering
\scriptsize
\setlength{\tabcolsep}{1pt}
\begin{tabular*}{\linewidth}{@{\extracolsep{\fill}}lcc@{}}
\toprule
Prediction & Exact & Trained \\
\midrule
Output length & 2.27 & 2.57 \\
Side of every crossover & 2.22 & 2.46 \\
One $\tau$, any two paths & 2.31 & 3.01 \\
One $\tau$, fixed prefill target & 4.76 & 6.77 \\
One $\tau$, single-target paths & 11.3 & 11.3 \\
\bottomrule
\end{tabular*}
\end{minipage}\hfill
\begin{minipage}[t]{0.53\linewidth}
\caption{Worst gap by KV-cache transfer (\%).}
\label{tab:transfer}
\centering
\scriptsize
\setlength{\tabcolsep}{1pt}
\begin{tabular*}{\linewidth}{@{\extracolsep{\fill}}lcccc@{}}
\toprule
Transfer & $\pi_0^\star$ & $\pi_2$ & Every request & $\pi_3$ \\
\midrule
Input tokens & 8.73 & 7.78 & 6.95 & 3.57 \\
Whole cache & 10.6 & 6.79 & 6.95 & 3.24 \\
No transfer & 10.1 & 3.65 & 6.95 & 2.36 \\
\bottomrule
\end{tabular*}
\end{minipage}
\end{table}

The gain of the split paths depends on the KV-cache transfer that a platform supports. Table~\ref{tab:transfer} compares the transfer of the input tokens, the transfer of the whole allocated cache, as the current NPU runtime performs it, and a platform without a transfer. With its own map, $\pi_3$ has the smallest gap in each case. Measured against the optimum with the transfer of the input tokens, its gap rises from 3.6 to 7.8\% with the whole cache and to 11.4\% without a transfer. The increase to 7.8\% could be avoided by a runtime that loads only the cache of the input tokens. The map should also be built for the supported transfer, because the worst gap for the whole cache rises to 16.6\% with the map for the input tokens.

Each evaluated pair needs the transfer in only one direction, from the target with the faster prefill. The dispatcher never selects the split path with NPU prefill on the GPU pairs, nor the one with CPU prefill on the CPU pairs. On the CPU pairs, where the NPU prefills and the CPU decodes faster, the path from the NPU to the CPU serves about 2\% of the requests, and without it the worst gap of the x86 pair would rise from 2.6 to 5.0\%. The cost of this direction is estimated from the measured one, and at twice this cost, leaving it out would still raise the worst gap from 2.6 to 3.7\%.

The transfer time has a smaller effect. This time is a fixed property of a platform and its runtime, and the map is built for it. As the transfer in both directions slows down from half to twice the profiled time, the worst gap of $\pi_3$ decreases and stays the smallest. A map that misjudges this time by 20\% raises it to at most 4.6\%. With the measured power for 1B and 3B on the MAXN pair, which is lower than assumed, the worst gap of $\pi_3$ remains less than half of those of the other policies.

An application that shows the first token before the cache moves gains less from the dispatcher, because the transfer time then counts toward decoding instead of the initial delay. With the energy unchanged, the worst gap of $\pi_3$ rises to 5.2\% and is still the smallest, and its P99 equals that of $\pi_2$. This is because, at $\gamma=0$, the split path with GPU prefill differs from the GPU-only path only in energy, and the output length decides between the two at most weights. $\pi_3$ therefore predicts for more requests, and the prediction often costs more than it saves.

\subsubsection{Prediction Cost}\label{sec:predictors}
Whether a predictor fits the latency budget of Section~\ref{sec:budget} depends on the processor that runs it. We compare the default predictor with three encoders from server scheduling, which we re-train on our workload, the BERT-base regressor of SSJF \cite{SSJF} and, with our own length boundaries, the DistilBERT classifier of S3 \cite{S3} and the BERT-based classifier of DynamoLLM \cite{DynamoLLM}. All three use the same split and the first 512 prompt tokens, each keeping the epoch with the lowest validation loss. They run on the CPU and, because serving systems usually run them on an accelerator, also on the Orin GPU with PyTorch in FP16, and their energy uses the active power of the processor. On the GPU at 408\,MHz, S3 takes 7\,ms while the GPU stays busy and 17\,ms after an idle interval, versus 183\,ms on the ARM CPU. SSJF and DynamoLLM, which both use BERT, take about twice as long in each case. On the GPU, all three therefore stay within the median budget of this pair, whereas none of them does on the ARM CPU.

\begin{figure}[t]
\centering
\includegraphics[width=0.97\linewidth]{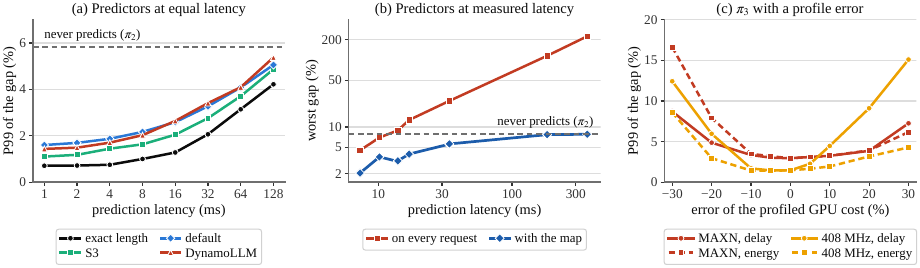}
\Description{Three line charts: P99 over a common latency, worst gap of real predictors over their latency on every request and with the map, and P99 over an error of the profiled GPU cost.}
\caption{Effect of the prediction cost and of the profile error.}
\label{fig:lessons}
\end{figure}

To isolate the effect of the latency, Fig.~\ref{fig:lessons}(a) assigns the same latency to the default predictor, S3, DynamoLLM, and the exact length. P99 rises with the latency for all of them, and at about 40\,ms, even the exact output length is no better than the default predictor at 10\,ms. The latency of a slow predictor should therefore be reduced first.

Predicting for every request costs more than it saves in most states. In Fig.~\ref{fig:lessons}(b), the worst gap grows with the latency, and every predictor is worse than $\pi_2$, which never predicts, in at least 87\% of the states. This is because one path is cheapest at every output length in 87\% of the combinations of request and state, where a prediction mostly adds cost.

The map removes this cost, because it skips the predictions that cannot change the path. With the default predictor, it outperforms predicting for every request in 97\% of the states and is worse in none. Without the prediction cost, the two differ in only 37 states, which confirms that the gain comes from the skipped predictions rather than from improved path selection. The flag $\chi$ matters most for a slow predictor. With it, the encoders on the CPU run for about 1\% of the requests, and none of these predictors exceeds the worst gap of $\pi_2$, whereas without it the worst gap reaches 90\%.

With the default predictor, the flag saves more than a quarter of the predictions and lowers the worst gap from 4.4 to 3.6\%. Since it assumes the exact length, it still allows some predictions that raise the gap, by up to 0.9 points, while the useful predictions that it skips cost at most 0.2 points. The profiles suffice for the flag, because fitting it to the workload does not lower the worst gap.

On a platform that serves a single user, the GPU is often idle before a request, and a small predictor on the CPU is then sufficient. S3 on the GPU has a smaller worst gap only while the GPU stays busy, 2.1 versus 3.6\% on the three Jetson pairs. After an idle interval, the two are about equal, and the default predictor needs at most 0.41\,M parameters instead of 66\,M in GPU memory.

The source of the remaining loss depends on the pair. In the state with the worst gap, for Llama-3.2-1B on the MAXN pair, more than half of the 3.6 points comes from the cost of the prediction and almost nothing from the profile. On the x86 pair, most of the loss comes from the profile, because the cost of a path during serving differs by a few percent from its profile, which is measured on a fixed text before deployment. The remaining loss could therefore be lowered by a faster predictor on the MAXN pair and by a more accurate profile on the x86 pair.

\subsubsection{Operating Conditions}\label{sec:conditions}\label{sec:sensitivity}

\begin{figure}[t]
\centering
\includegraphics[width=0.90\linewidth]{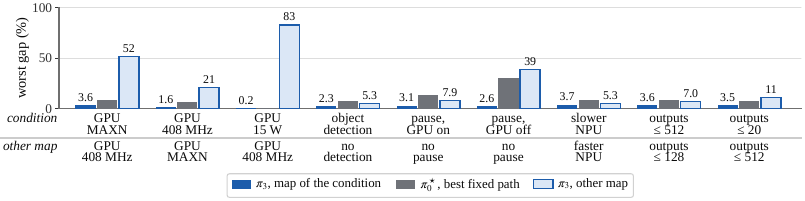}
\Description{Bars of the worst gap for nine conditions: the dispatcher with the map of the condition, the best fixed path, and the dispatcher with the map of another condition, which reaches 83 percent.}
\caption{Worst gap under each condition.}
\label{fig:conditions}
\end{figure}

A change of the clock or the temperature could change the delay and energy of a processor \cite{edgethermal2026} and thereby make its map outdated. Fig.~\ref{fig:conditions} compares $\pi_3$ with the map of the condition and with a map built for another one, across three GPU settings, concurrent object detection, two pauses, a slower NPU, and two output ranges. The delays of a pause and an assumed slowdown of the NPU by 7.5\% in decoding and 5\% in prefill are added to the measured costs, whereas the other conditions are measured, MODE\_15W with 60 requests of Llama-3.2-3B. With the map of the condition, $\pi_3$ has the smallest worst gap in each of the nine conditions and shares it only with $\pi_2$, for outputs of at most 20 tokens. The best fixed path loses the most when the GPU is powered off before a request, because the wake-up delay makes the NPU cheaper for short inputs and leaves the GPU cheaper for long ones. With the other map, however, $\pi_3$ is worse than the best fixed path in five of them.

The loss with the map of another condition follows how far the condition shifts the tie weights. Object detection with YOLOv8n \cite{yolov8} on a video at 15 frames per second, measured with 250 requests of Llama-3.2-3B, lengthens both phases of the GPU path by up to 18\%. It shifts the tie weights little, and the worst gap with the other map rises only to 5.3\%. Another clock changes the delay of the GPU by more than its energy, and this gap rises to 52\% in MAXN mode. In MODE\_15W, it reaches 83\% with the map of 408\,MHz. A dispatcher should therefore distinguish the conditions that change the balance between the two targets, such as the clock, the power mode, and a GPU that is powered off, whereas it tolerates a moderate load.

The dispatcher could recognize these conditions at almost no cost, because the operating system reports the clock and the power mode and the dispatcher knows when it last used the GPU. For a clock without a map, scaling the GPU delays and energies of another map by their median ratio in five measured requests lowers the worst gap to below 5\%, whereas scaling the delays alone leaves up to 12\%. A power mode needs its own map. In MODE\_15W, the NPU-only path is cheapest for almost every request, and $\pi_3$ with a corrected map loses more than the best fixed path, because an error of the correction only adds cost.

The output range of the map should match the deployment as well. A map that ends at 128 tokens doubles the worst gap of $\pi_3$, because the stored paths are chosen without the longer outputs. For requests with at most 20 output tokens, a map up to 512 tokens raises it above that of the best fixed path, because the map then weights lengths that do not occur. The weighting of the lengths inside this range matters less, because the entries whose stored path depends on it mostly go to Stage~3. On the whole workload, another weighting keeps the worst gap at or below 5.2\%.

The tie weight also tells which quantity a profile has to capture accurately. A profile error changes the path only near the tie weight, where a relative error in delay enters the cost with the weight $w$ and one in energy with $1-w$. On the MAXN pair, which ties near the middle of the range, an error in either quantity matters, as Fig.~\ref{fig:lessons}(c) shows. On the CPU pairs, which tie only at a high weight, an error of 20\% in the energy of the CPU keeps the worst gap of $\pi_3$ at or below 4\%, whereas the same error in its delay raises it above 7\%. For the same reason, $\pi_3$ still has the smallest worst gap when the energy of the x86 CPU, whose counter excludes the memory, is raised by 20\% in the map and the trace. In terms of delay, $\pi_3$ outperforms the best fixed path on the x86 pair with an overestimate of 3\%, about the largest median deviation of our profiles from the measured requests, but not with one of 5\%. On the GPU pairs, it does so with an error of up to 10\% in delay or energy.

The path selected for one request also affects the next request, because the GPU powers off while the NPU decodes, which delays the next GPU prefill. We therefore replay sequences of the test requests for Llama-3.2-3B on the MAXN pair, in which the previous path and pause determine whether the GPU is still powered at each request. With mean pauses of 2 to 30\,s, $\pi_0^\star$ costs up to 17\% more in total than $\pi_3$, $\pi_2$ up to 4.9\% more, and predicting for every request up to 3.0\% more. With a mean pause of only 0.5\,s, however, the GPU-only path costs up to 3.3\% less than $\pi_3$, because it keeps the GPU on.

\subsection{Discussion}

For a dispatcher, another NPU or a processor at another clock is another hardware combination, whose regimes follow from its profiles in the same way. Dispatch is needed where the two targets have opposite strengths, one in delay and the other in energy, and the preference favors neither clearly. As the faster target loses its delay advantage, the need for dispatch first grows and then disappears, as Fig.~\ref{fig:regime-map}(b) shows for the GPU. The two CPU pairs, on which the NPU path consumes far less energy at every length, have only 30 contested states of 984. A slower processor could need more dispatch, not less. A power mode and a dispatch policy should therefore be chosen together.

The available paths and the profile set what a dispatcher could gain. A prediction only refines it. Without a split path, a request on the GPU pairs has to accept either the slow prefill of the NPU or the high decoding energy of the GPU, whatever length is predicted. On each evaluated pair, one direction of the transfer is sufficient, and the profiles show which one before a runtime implements it. When an NPU shares memory with the host, or when its compiler keeps the KV cache and the weights compatible with the other target, the transfer and the second copy of the model could cost less, and the regimes move as Fig.~\ref{fig:regime-map}(c) shows. On the evaluated platforms, the worst gap rises from 3.6 to 7.8\% without the prediction, to 11.4\% without the split paths, and to 52\% in MAXN mode with the map of the other clock. A designer should therefore first provide a KV-cache transfer between the targets and let the dispatcher recognize the clock and the power state of the processors.

A runtime decision should use the cheapest information that settles it and turn to a prediction last. The preference is known at arrival and a table lookup by input length takes at most 0.03\,ms, whereas the output length needs a prediction of 10\,ms on average on the Orin. The three stages of the dispatcher follow this order, and the predictor runs for only 9\% of the requests over all states. The analysis of which information each preference needs should be completed offline, because an embedded platform needs its limited computation, memory, and energy for inference. Before asking how to predict the output length, an on-device system should therefore determine from the profiles of its processors whether it has to be predicted at all.

Whether per-request dispatch is worth its cost in an application depends on its preferences and on how often it calls the model. When the regime map settles every supported preference on one target, one model copy is sufficient. Otherwise, one target alone loses up to 17\% in our states, and two copies are worth their cost in a range of request intervals that can be computed before deployment. When requests follow each other faster than an unused processor powers off, a single-target path avoids the wake-up and can cost less in total than the optimal path for each request. The second copy takes additional memory, because Q8\_0 and INT8 copies cannot share weights, and it draws idle power between the requests. When the interval exceeds the energy saved per request divided by this power, one copy consumes less energy. On our platforms, the GPU powers off after about 2\,s. When $\pi_3$ sends most requests to the NPU, the energy that it saves per request over the GPU-only path covers the additional 2.5\,W of the NPU for 5 to 59\,s, depending on the preference, model, and clock. Two copies suit a robot that is called every few seconds rather than a home hub with minutes between requests.

The dispatcher separates what depends on the processors from what depends only on the model. A new processor needs 57 profiling runs per model and condition and, for a split path, a cache conversion, while the length predictor of a model serves every pair. Where two processors tie at a high weight of the delay, these runs have to measure the delay accurately, whereas a rough energy measurement could be sufficient. A new preference needs no measurement, and another predictor changes only the flag. The method reads only the delay and energy of each path and could carry over to other processors and runtimes, whereas our weights, budgets, and gaps are specific to the evaluated processors and the energy accounting.

Several limitations remain. The dispatcher is executed online on the MAXN pair, without a concurrent load that changes between requests. On the other pairs, the test requests are measured on each target and the split paths are composed. For the split path with NPU prefill, which only the CPU pairs use, the transfer cost is estimated and the answers are not evaluated. The benefit over an input-length table shrinks with a slower predictor and requires a predictor trained on requests of the deployment. A map that keeps every request on the NPU gives no new measurement of the GPU cost, and a change of its speed is then visible only through the clock and power mode that the system reports. The dispatcher also serves one SLM at a time without a thinking mode, whose token budget would set the output length, and dispatches each request without regard to later ones.

\section{Conclusion}
\label{sec:conclusion}

This paper characterized what decides the execution path of a request on heterogeneous on-device platforms, and derived a regime-aware dispatcher from this characterization. For a given model and output range, the hardware determines in advance what a dispatcher has to know about a request. The delay and energy of the two targets show whether the preference alone, the input length, or the output length decides the path, and their tie weight explains where the need for per-request dispatch concentrates. This need is largest while several paths remain competitive over different request lengths. Before the full profiles are measured, profiles at four length combinations can narrow down where this need arises, since they exclude 68\% of the evaluated states and retain every contested one. The full profiles then give a latency budget beyond which even an exact output-length prediction is not worth its cost.

The profiles of four pairs and four models showed that the preference alone decides the path in 67\% of the states. In a trace-based evaluation with input-length KV-cache transfer, the dispatcher therefore ran the default predictor for only 9\% of the requests over all states. It kept the total cost per state within about 3.6\% of the optimum, compared to 8.7\% for the best fixed path. Executed on the Orin in a state where the output length matters, it predicted for only about a third of the requests and stayed within 1\% of the cost of predicting for all of them. The gain was larger for the initial response than for completion. The dispatcher requires a predictor trained on requests of the deployment. Future work will weigh the token budget for reasoning against answer quality.
\begin{acks}
This work was supported by the IITP grant funded by the Korea government (MSIT) (No.~RS-2024-00339187, Core Technology Development of On-device Robot Intelligence SW Platform). We used Anthropic Claude to assist with the measurement and analysis code and with editing the text, and we reviewed its output.
 
\end{acks}

\bibliographystyle{ACM-Reference-Format}
\bibliography{refs}

\end{document}